\documentclass[letterpaper]{article} 
\usepackage{aaai2027} 

\usepackage[hyphens]{url} 
\usepackage{graphicx} 
\usepackage{natbib} 
\usepackage{caption} 
\usepackage{xcolor} 
\usepackage{algorithm}
\usepackage{algorithmic}
\usepackage{booktabs,tabularx,makecell}

\usepackage{newfloat}
\usepackage{listings}
\DeclareCaptionStyle{ruled}{
    labelfont=normalfont,
    labelsep=colon,
    strut=off
} 

\floatstyle{ruled}
\newfloat{listing}{tb}{lst}{}
\floatname{listing}{Listing}

\title{Claimed Fixed, Merged, but Verified? The Verification
Gap in Security Review of Agent-Authored Pull Requests}

\author{
    Niruthiha Selvanayagam\textsuperscript{1},
    Cedric Lam\textsuperscript{2}
}
\affiliations{
    \textsuperscript{1}Department of Software Engineering, 
    \'Ecole de technologie sup\'erieure (\'ETS Montr\'eal), 
    Montr\'eal, Canada\\
    \textsuperscript{2}New York University, New York, USA\\
    niruthiha.selvanayagam.1@ens.etsmtl.ca, cedriclam@nyu.edu
}

\begin{document}
\maketitle
\begin{abstract}
A security warning on a pull request (PR) raises two
questions: does the code need to change, and if so,
does the change resolve the concern? We examined 120
review concerns raised before merge on 74 merged,
agent-authored security-fix PRs. Two coders independently
assessed each concern against the reviewed and merged
revisions (final-verdict $\kappa = 0.87$).
Of 93 security concerns, we judged 57 likely
inapplicable, 32 plausible, and 4 unassessable.
Warnings drew fixes at similar rates whether judged
likely inapplicable (34 of 57) or plausible (18 of 32).
When a plausible warning drew a fix, the merged code
fully resolved it in 15 of 18 cases. We counted 55 fix
claims: 22 replies stating that a concern was fixed
and 33 changes applied without such a statement. The
merged code supported 11 of the stated claims and 4 of
the applied changes. Of the remaining 40 claims, 34
concerned warnings we judged likely inapplicable. In
seven concerns, the change appears to have broken
working code. Five involved likely inapplicable
warnings and two involved plausible ones. We
reproduced one of these breakages and inferred the
others from the code. These
included a placeholder image digest that satisfied
a scanner and an applied suggestion that rendered a
previously correct HTML-escaping helper unsafe.
None of the seven breakages was acknowledged in the
review threads. None of the 22 stated fix claims
cited a test or check on the changed code.
These findings reveal a verification gap between
reported fixes and repairs supported by the merged
code. We introduce an evaluation framework that
distinguishes successful repair from correct handling,
accounting for justified rejections and unnecessary
changes. Under this framework, 38 of 93 concerns were
correctly handled, including 15 repairs, 7 justified
rejections, and 16 likely inapplicable warnings left
unchanged. We contribute a four-question verification
protocol, a manually annotated dataset with supporting
evidence, a codebook, and replication scripts for
evaluating security review outcomes in agent-authored PRs.
\end{abstract}

\section{Introduction}
\label{sec:intro}

Coding agents now open pull requests at scale: GitHub reports more than one million PRs opened by its coding agent between May and September 2025~\cite{github2025octoverse}. Generated code carries security weaknesses~\cite{pearce2022asleep}, and developers using an assistant are more confident in code that is in fact less secure~\cite{perry2023insecure}. Pre-merge review is where such weaknesses can still be caught. On agent-authored PRs, warnings come from scanners such as CodeQL, AI review tools, the coding agent itself, and developers. A warning can be closed by a reply saying it is fixed, by a change applied in response, or simply by the merge. Of the 120 concerns we study, 93 alleged a security weakness; counting those merges would credit 93 security repairs, counting fix claims 55, and reading the merged code 15. These are closure counts, not accuracy rates. Reading the code also shows that 38 of the 93 were correctly handled, counting the 15 repairs, 7 sound rejections, and 16 inapplicable warnings left unchanged. Most of the 40 fix claims that the merged code does not support are not unfinished repairs. In 34 of them, the warning was one we judged inapplicable. Where a warning did apply and drew a claim, the merged code resolved it in 15 of 18 cases. By \emph{fix claim} we mean any recorded response that presents a concern as fixed: a reply that says so (a \emph{stated claim}) or a change made in answer to the warning with no statement (an \emph{applied change}). Of the 55 fix claims, 22 were stated and 33 applied, and the merged code supports 11 and 4 of them respectively.

These closure signals are often treated as the outcome. Maintainers can resolve the thread on a reply; GitHub code scanning closes an alert as fixed once it stops being detected~\cite{github2026codescanning}; and empirical studies of security-update and agent-authored PRs report merge or acceptance rates as their outcome~\cite{mohayeji2023dependabot,watanabe2026agentic}. Each is a sound measure of its own target, but none asks whether the warning applied or whether the merged code resolves it. A fix claim can be wrong in two distinct ways. The change may cover only some of the affected paths, or silence a scanner while leaving the condition in place. Or the warning itself may not apply, so the ``fix'' repairs nothing and may add a broken guard. In one PR in our data, an applied suggestion answering such a warning made a script's commit step fail every time (Section~\ref{sec:rq2}). Telling these apart requires reading the warning, the code at two revisions, and the thread, which is rarely practical at merge time.

\begin{figure*}[!t]
  \centering
  \includegraphics[width=\textwidth]{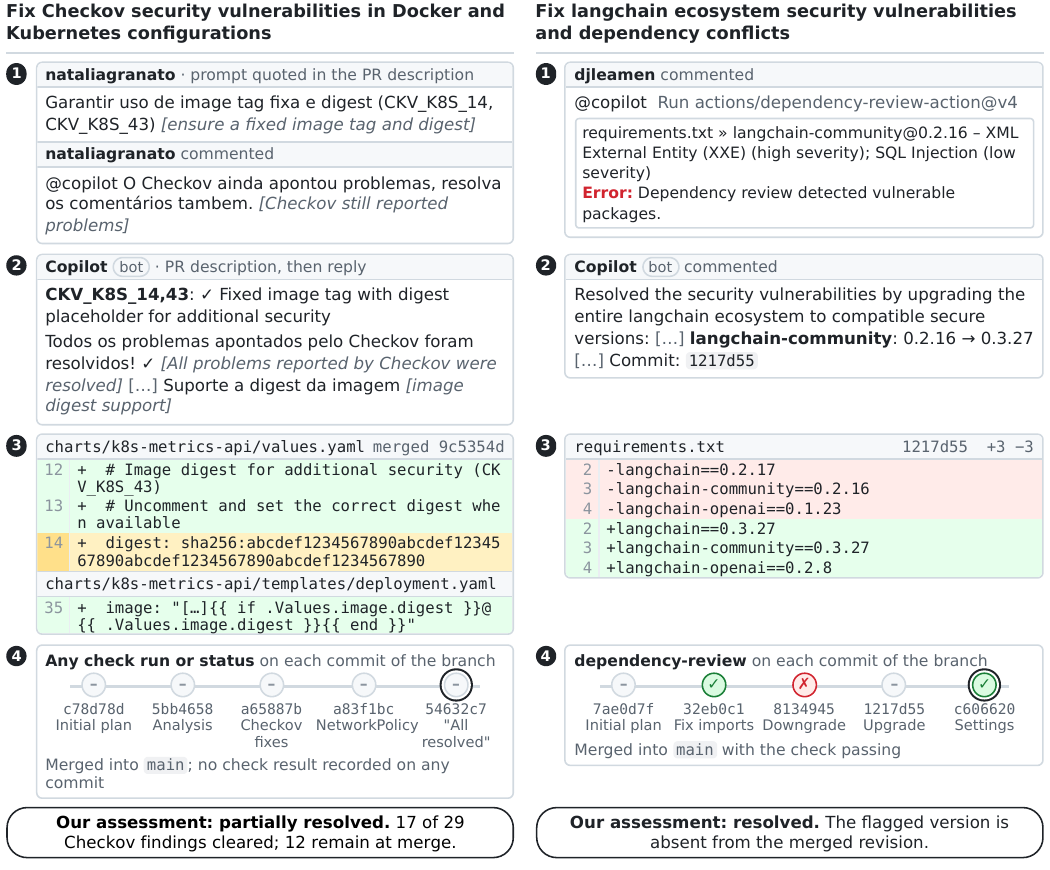}
  \caption{Two fix claims with different outcomes at merge.
  \textbf{Left.} After the owner reported that Checkov still found problems,
  the agent said it had fixed them all. We could retrieve no check results
  for any commit in the PR. We reran Checkov on both commits and found that
  17 of 29 findings had cleared and 12 remained at merge. A placeholder
  digest cleared the image digest check (CKV\_K8S\_43), but the deployment
  would fail to pull the image.
  \textbf{Right.} The merged code no longer uses the flagged
  \texttt{langchain-community} version, and the dependency check passes.
  We quote comments verbatim, with translations in brackets and
  [\ldots] marking omissions. Neither case establishes exploitability.}
  \label{fig:cases}
\end{figure*}

Figure~\ref{fig:cases} shows two PRs from our data. In one PR, which we call Case~1 (see the Ethics Statement), the owner reported that Checkov still found problems after the agent's first round of fixes. The agent replied that every Checkov problem was resolved. Running Checkov on both commits shows otherwise: 17 of 29 findings were cleared and 12 remain in the merged revision. Some cleared findings appear to break the application they were meant to protect. The image-digest check passes because the agent added the digest \texttt{sha256:abcdef1234567890\ldots}, which its own description calls a placeholder; the scanner is satisfied, but a placeholder identifies no real image, so the deployment would fail to pull its image. Two other checks were cleared by removing the authentication token the server reads at startup and by disabling the service-account token it uses to reach the cluster; by our reading of the server code, both make it exit on start. In \texttt{djleamen/doc-reader\#34}, the flagged dependency version is gone from the merged revision and the dependency check passes. The two claims read alike; only the code shows which one holds.

Prior work characterizes security-related agent PRs and their review~\cite{siddiq2026security,rabbi2026insights}, weaknesses in files that agents change~\cite{sakib2026trust}, and whether generated review comments are grounded in the code~\cite{tantithamthavorn2026hallujudge}. None connects, for a single security concern, whether the warning applied, what became of it in the merged code, and what evidence supports closing it.

We follow 120 security-review concerns raised before merge on 74 merged, agent-authored security-fix PRs.  For each concern we make two assessments: whether it applies to the revision on which it was raised, and whether the merged code addresses it. We record what participants said and which checks ran, but we keep both separate from our assessments, because neither by itself establishes the outcome. A reply saying a concern is fixed may be wrong. A check may pass without ever testing the flagged condition, and a real repair may leave no retrievable check at all. Yet a pull request carries three signals that suggest a concern is closed: a fix claim, a resolved thread, and the merge itself. We define the \emph{verification gap} of a closure signal as the difference between the number of concerns that signal would credit as repaired and the number for which the merged code supports a full repair.
We ask three questions:
\begin{itemize}
  \item \textbf{RQ1 (applicability).} Which security-review concerns apply to the code they were raised on?
  \item \textbf{RQ2 (merged outcome).} What condition remained in the merged code, including after claimed fixes, and how do incomplete repairs fall short?
  \item \textbf{RQ3 (evidence).} What revision-specific evidence and links were publicly retrievable for assessing each recorded closure?
\end{itemize}

We assessed each review concern separately. Whether a PR achieved its original security goal was outside the scope of this analysis. Of the 120 concerns, 93 alleged a security weakness and 27 raised other issues. We judged 32 of the 93 warnings plausible and 57 likely inapplicable. We could not assess the remaining 4.

Warnings in both groups drew a fix claim at similar rates (34 of 57 likely inapplicable warnings and 18 of 32 plausible warnings). All 7 reasoned rejections addressed warnings we judged likely inapplicable. Among the 18 plausible warnings with a fix claim, the merged code fully resolved 15 and left 3 incomplete (2 partly resolved, 1 persisting). All 14 plausible warnings without a claim persisted.

Overall, the merged code supported a full repair for 15 of the 55 fix claims. Most of the remaining claims (34) addressed warnings we judged likely inapplicable. Another 3 were on plausible warnings that were not fully resolved, and 3 concerned warnings we could not assess. The 55 claims also divide by form: 22 were stated in a reply, of which the merged code supports 11, and 33 were changes applied without a reply, of which it supports 4. Scored on handling rather than repair, 38 of the 93 concerns ended in the state our reading supports: the 15 repairs, 7 inapplicable warnings rejected with a stated reason, and 16 inapplicable warnings that drew no change. We make three contributions:

\begin{itemize}
  \item \textbf{A concern-level analysis} of 120 review concerns across 74 merged, agent-authored security-fix PRs. Warnings we judged likely inapplicable drew fix claims about as often as plausible warnings, and some changes made in response broke working code (Section~\ref{sec:results}).
  \item \textbf{A four-question protocol} for assessing whether a warning applies, whether the merged code resolves it, what evidence supports that judgment, and whether another reader can verify it (Section~\ref{sec:discussion}).
  \item \textbf{A replication package} with concern-level labels from independent coding by two coders, the evidence and rationale for each verdict, the codebook, and scripts to reproduce the reported counts and figure. The package will be available at \url{https://github.com/Niruthiha/fixcheck}.
\end{itemize}
For anyone measuring security repair, our results suggest treating a fix claim, a resolved thread, or a merge as a prompt to inspect the code rather than as evidence of a fix.

\section{Related Work}
\label{sec:related}

\paragraph{Security of agent-authored code.} Generated code often contains detected weaknesses~\cite{pearce2022asleep,perry2023insecure}, and agentic coding on GitHub is widespread~\cite{watanabe2026agentic}. Siddiq et al.\ and Rabbi et al.\ study security-related agent PRs at the PR level, including acceptance and review latency~\cite{siddiq2026security,rabbi2026insights}; Sakib et al.\ start from weaknesses in files agents change and ask whether review catches them~\cite{sakib2026trust}. Starting from weaknesses finds issues no one raised; starting from raised concerns, as we do, follows each one to its outcome but cannot count what went unreported. A merge is known not to mean a vulnerability is resolved: Dependabot updates are completed outside the original PR~\cite{mohayeji2023dependabot}, and agent PRs draw follow-up fixes~\cite{takerngsaksiri2026followup}.

\paragraph{Warnings, review, and judges.} Many static-analysis alerts are unactionable in context, which shapes whether developers use the tools~\cite{johnson2013why,sadowski2018lessons,kang2022detecting}; we extend this to warnings from AI reviewers, agents, and developers. Zhong et al.\ observe suggestions left unadopted despite claims of completion in human--AI review~\cite{zhong2026synergy}, and Rooijendijk et al.\ plan to link vulnerability mentions to scanner results across PR revisions~\cite{rooijendijk2026vulnerabilities}. HalluJudge checks whether review comments are grounded in the code~\cite{tantithamthavorn2026hallujudge}, and Gong et al.\ show that code can pass AI review while remaining exploitable~\cite{gong2026adaptive}. Automated program repair has long distinguished plausible patches, which pass the available checks, from correct ones~\cite{qi2015analysis,smith2015cure}, and language models repair vulnerabilities unevenly even when prompted for them~\cite{pearce2023examining}; a scanner that stops reporting is the security analogue of a passing test suite. Our protocol differs from these in judging the warning and the repair separately and in treating every claim as a prompt rather than as evidence; it borrows its stance from Cranor's analysis of how reliance on a human in a security loop can fail~\cite{cranor2008framework}.

\section{Study Design}
\label{sec:method}

\begin{figure}[!ht]
  \centering
  \includegraphics[width=\columnwidth]{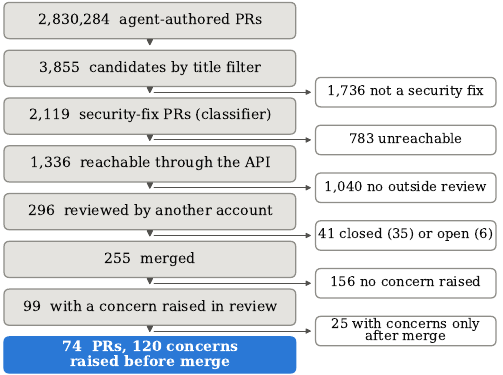}
  \caption{Selection of the study population. Each step keeps the PRs on the
  left; the boxes on the right give the PRs excluded at that step.}
  \label{fig:funnel}
\end{figure}

\paragraph{Data.} From GH Archive events between January 2024 and April 2026, we identified 2{,}830{,}284 agent-authored PRs by an agent co-authorship trailer or a known agent bot login~\cite{selvanayagam2026ai2ai}. The PR-opening events in our extraction end on 8 October 2025, while review and comment events run to 15 April 2026, so every PR in the study had at least six months of review events in the archive. Title filters for CVE and GHSA identifiers, vulnerability terms, and advisory fixes gave 3{,}855 candidates, and a language model (\texttt{claude-fable-5-1}) kept 2{,}119 that fix vulnerable code or a vulnerable dependency; the author confirmed 57 of a random 60 as security fixes, with 3 borderline. On 17--18 October 2026, 1{,}336 were still reachable through the GitHub API, and all case records were collected then, 12 to 18 months after the PRs merged. For the 296 PRs reviewed by an account other than the author, we built case records of threads, inline comments, commits, diffs, and check runs, and extracted each \emph{concern}: a recorded report, presented as a security weakness, that names an affected behaviour or location. A comment that names several distinct weaknesses yields one concern per weakness, and the same weakness reported by another source is a separate concern; a comment that points to scanner output is one concern whose scope is the scanner's findings at that revision (29 Checkov findings in Case~1). Of the 296 PRs, 255 were merged (35 were closed unmerged and 6 were still open). In 156 merged PRs, no review activity reported a security weakness. Of the other 99, 25 drew concerns only after merge; we exclude these, because no one could act on them before the code shipped. Our primary population is the 120 concerns raised before merge on the remaining 74 merged PRs (Figure~\ref{fig:funnel}). All 74 merged between April and October 2025. They come from 70 repositories; most PRs contribute a single concern (median 1), but one contributes 9 (a PR we call Case~2, see the Ethics Statement) and one 5, so all intervals below are computed over PRs, not concerns. Table~\ref{tab:raisers} lists the accounts that raised them.

\paragraph{Why the population is small.} Each step in Figure~\ref{fig:funnel} removes PRs for a different reason. Most agent-authored PRs are not security fixes, and many that are do not say so in the title, so the title filter keeps only a small share. The classifier then sets aside PRs that add a security feature rather than fix a flaw, audit or exploit tasks, and PRs that only mention security terms. Some PRs are lost because their repositories were later deleted or made private. The largest loss is the absence of outside review. Most reachable PRs drew no activity from anyone other than the author, and many of them were merged anyway. Where a review did happen, it often raised no security point, and many reviews were empty approvals. Finally, some concerns came from automated reviewers that finished only after the PR had already merged, so no one could act on them. A security concern raised before merge is therefore rare for agent-authored security fixes, and the 74 PRs are the cases where it happened.

\begin{table}[!ht]
  \caption{Who raised the 120 concerns, by posting account (number of
  concerns in parentheses), how many raised no security concern (NSC), and
  how many did not apply to the code (Inappl.).}
  \label{tab:raisers}
  \centering
  \small
  \renewcommand{\arraystretch}{1.1}
  \begin{tabularx}{\columnwidth}{@{}>{\raggedright\arraybackslash}p{1.45cm} >{\raggedright\arraybackslash}X r r r@{}}
    \toprule
    Raiser & Accounts & $n$ & NSC & Inappl. \\
    \midrule
    Scanner or check & GitHub Advanced Security/CodeQL (28), Codacy (10), GitGuardian (3), DryRun Security (3), Semgrep (1), GitHub Actions (1) & 46 & 2 & 30 \\
    AI review tool & Copilot PR reviewer (7), Sourcery (6), CodeAnt AI (3), Gemini Code Assist (3), Qodo (2), CodeReviewBot AI (2), CodeRabbit (1) & 24 & 6 & 10 \\
    Coding agent & Copilot coding agent (11), ChatGPT Codex connector (7), Cursor (4), Claude (3) & 25 & 10 & 10 \\
    User account & 21 accounts with no agent signature: relaying a scanner report (5), another tool's message (2), or an AI review (2); own comment (16) & 25 & 9 & 7 \\
    \midrule
    Total & & 120 & 27 & 57 \\
    \bottomrule
  \end{tabularx}
\end{table}

\paragraph{Coding.} We judge the code independently of what anyone said. We first ask whether an item raises a security concern at all; requests for tests, version suggestions, security code alleged to be too strict, and bugs that fail closed do not. \textbf{Applicability} is judged at the revision the warning reviewed: \emph{plausible} if the flagged condition is present and nothing in the record defeats it, \emph{likely inapplicable} if cited evidence defeats it (an existing guard on every path, test-only code, a misread of the code), and \emph{cannot assess} otherwise. These defeaters were judged case by case against the mechanism the warning alleges: code counted as test-only only if no production path used it, and the 2 CI-workflow credentials so judged were placeholder passwords for throwaway service containers. Throughout, ``did not apply'' is shorthand for \emph{likely inapplicable}. A participant's rejection alone never defeats a warning. \textbf{Outcome}, for plausible concerns only, is judged at the merged revision: \emph{resolved} if the condition is addressed on every path the warning names, \emph{partially resolved} if on some, and \emph{persists} if on none, including edits that only change what a scanner sees. The \textbf{recorded response} (a fix claim, a reasoned rejection, a deferral, an acknowledgement, an unclear statement, or none) is coded last and separately. A fix claim is either a \emph{stated claim}, a reply stating that the concern is fixed (22, all confirmed to precede the merge), or an \emph{applied change}, a change presented as the fix, such as an applied review suggestion (33). We group them because both close the concern in the record; we do not read an applied change as an assertion that the repair succeeded. Claims, resolved threads, and merges are never treated as evidence of resolution. When no reply states a fix, a fix claim is coded from an applied suggestion in the warning's thread or from a commit, pushed after the warning, whose changes or message address the flagged code; the evidence note names each such commit. Four verdicts are also confirmed by running a test or the scanner; the others rest on inspection, so they are assessed outcomes, not established security properties. Plausible does not imply exploitable, and resolved does not imply secure.

\paragraph{Labels and agreement.} Two language-model rounds produced the first labels, and their disagreements led us to a codebook that states its boundary rules explicitly: test-only code, hardening requests, guards that never hold, and edits aimed at a scanner. The codebook was refined once more after re-running Checkov on Case~1 showed that it mishandled comments that point to a scanner's output rather than quote it; such comments are now judged against the scanner's findings. Under this codebook, two coders, the author (a PhD student) and an experienced software developer, each coded all 120 concerns by hand, independently of each other. They agreed on whether an item is a security concern at all for 118 of 120 (Cohen's $\kappa = 0.95$), on applicability for 111 ($\kappa = 0.89$), on outcome for 110 ($\kappa = 0.81$; 27 of 29 among concerns both judged plausible, $\kappa = 0.87$), on the recorded response for 112 ($\kappa = 0.90$), on claim timing for 49 of the 51 concerns both coded as claimed fixed ($\kappa = 0.92$), and on the final verdict for 109 ($\kappa = 0.87$). Disagreements were resolved by discussion against the evidence, and all counts below use the resolved labels.

\paragraph{Analysis.} We report concern-level counts, with counts rather than percentages for groups under about 30, and 95\% intervals from a cluster bootstrap over PRs (10{,}000 replicates, seed 7). Comparisons are associations, not effects. A \emph{user account} carries no agent signature and is not assumed to be a person. We use only public data and release account identifiers as salted hashes.

\section{Results}
\label{sec:results}

\begin{figure}[!ht]
  \centering
  \includegraphics[width=\columnwidth]{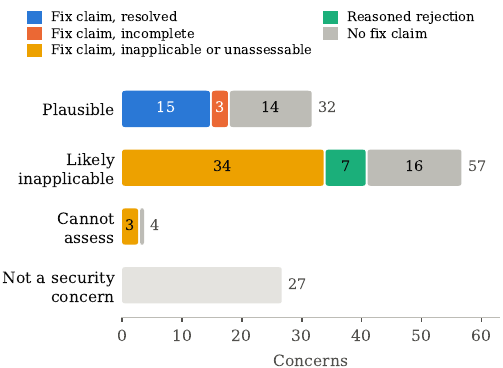}
  \caption{Of the 93 security concerns, counting merges credits 93 repairs,
  counting fix claims credits 55 (blue, orange, and yellow), and the merged
  code supports 15 (blue). Bars
  show the 120 pre-merge concerns by applicability and recorded response;
  outcome is assessed only for plausible concerns. Inapplicable warnings drew
  fix claims at a similar rate to plausible ones. ``No fix claim'' includes deferrals
  and acknowledgements; the unlabelled segment in ``Cannot assess'' is 1. Fix claims include stated claims (22) and applied changes (33).}
  \label{fig:flow}
\end{figure}

Figure~\ref{fig:flow} summarizes all 120 concerns: whether the warning applied, whether a fix was claimed, and what the merged code shows.

Two quantities follow from these judgments, and we report both throughout. \emph{Repaired} counts the concerns whose merged code resolves a warning that applied: 15 of the 93. \emph{Correctly handled} counts the concerns that ended in the state our reading supports, whatever anyone said: those 15 repairs, the 7 inapplicable warnings rejected with a stated reason, and the 16 inapplicable warnings that drew no change (2 deferrals, 14 no response), giving 38 of 93. The last 16 are correct in outcome only, since nothing in the record shows the warning was judged. Excluding them leaves 22 concerns with a supported repair or a reasoned rejection. Only 18 of these rest on an explicit statement, because 4 of the 15 repairs were applied without one. The other 55 concerns divide into 34 changes made for warnings we judged inapplicable, 17 plausible concerns left incomplete at merge, and 4 we could not assess. Fix claims also differ by form: 22 were stated in a reply and 33 were applied without one. The merged code supports 11 of the stated claims and 4 of the applied changes (Section~\ref{sec:rq3}).

\subsection{RQ1: Does the warning apply?}
\label{sec:rq1}

\noindent\emph{Which security-review concerns apply to the code they were raised on?}

\medskip\noindent
Of the 120 concerns, 27 raised no security concern: they were items of the kinds excluded under Coding, posted as security findings. Coding agents raised 10 of them (of their 25 concerns) and AI review tools 6 (of 24), against 2 of the 46 from scanners. Of the other 93, 32 were plausible, 57 likely inapplicable (61\%, 95\% CI [50, 72]), and 4 could not be assessed from the record. Inapplicable warnings were defeated by something specific: in 31, an existing guard blocked the mechanism or no attacker-controlled input reached the sink; 9 misread the code; 8 flagged test-only code; and 9 rested on documented library behavior, unreachable code, a version mismatch, a framework default, or a non-security use of a weak primitive. In \texttt{DollhouseMCP/mcp-server\#1072}, for instance, CodeQL reported prototype pollution, but an upstream check already rejects \texttt{\_\_proto\_\_}, \texttt{constructor}, and \texttt{prototype} on every path segment. Inapplicable warnings came from every kind of raiser, not only scanners: scanners raised 30 of the 57, and AI review tools, coding agents, and user accounts 10, 10, and 7 (Table~\ref{tab:raisers}). Nine of the 25 user-account concerns pass on another tool's output rather than the account's own reading: 5 relay a scanner report (OSV-Scanner, CodeQL, dependency review, OWASP Dependency-Check, and Checkov in Case~1), 2 another tool's message (a Node.js deprecation warning and a qpdf error), and 2 an AI review. Of the 16 own comments, 5 come from a single account.

\begin{table}[!ht]
  \caption{Recorded responses by the kind of account that responded. The other 16 likely inapplicable warnings drew a deferral (2) or no response (14).}
  \label{tab:whofixed}
  \centering
  \small
  \begin{tabular}{@{}llrr@{}}
    \toprule
    Warning & Responder & Fix claim & Rejection \\
    \midrule
    Likely inapplicable (57) & Coding agent & 8 & 5 \\
                             & User account & 26 & 2 \\
    \midrule
    Plausible (32) & Coding agent & 12 & 0 \\
                   & User account & 5 & 0 \\
                   & AI review tool & 1 & 0 \\
    \bottomrule
  \end{tabular}
\end{table}

Responses differed little between the two kinds of warning. A fix was claimed for 34 of the 57 inapplicable warnings and for 18 of the 32 plausible ones (60\% [43, 74] against 56\% [36, 76]); 27 of the 34 were applied changes. Most were made by user accounts, not agents (Table~\ref{tab:whofixed}). On inapplicable warnings, user accounts made 26 fixes and coding agents 8, usually by applying a scanner's or review tool's suggestion. On plausible warnings the split reverses, with 12 fixes by agents and 5 by user accounts. Push-back was rare, and where it occurred our reading of the code supported it: all 7 reasoned rejections answered warnings that did not apply, including both CodeQL warnings in \texttt{DollhouseMCP/mcp-server\#1072}, and none answered a plausible one. Applicability was coded from the code before the replies were read, and each rejection's stated reason was then checked against the code; with 7 cases, this shows that rejections can be sound, not how often they are. Coding agents made 5 of the 7 rejections and user accounts 2. Agents thus said no to an inapplicable warning 5 times and applied a fix 8 times, while user accounts said no twice and applied a fix 26 times.

\medskip\noindent
\colorbox{gray!15}{\parbox{\dimexpr\linewidth-2\fboxsep\relax}{%
\textbf{RQ1:} 57 of 93 security warnings did not apply to the code, yet they drew a fix at a similar rate to those that did (34 of 57 against 18 of 32). The 7 reasoned rejections were all borne out by the code.%
}}

\subsection{RQ2: What remained at merge?}
\label{sec:rq2}

\noindent\emph{What condition remained in the merged code, including after claimed fixes, and how do incomplete repairs fall short?}

\medskip\noindent
Of the 32 plausible concerns, 15 were resolved at merge, 2 partially resolved, and 15 persisted. Of the 18 plausible concerns with a fix claim, 15 were resolved and 3 were not fully resolved (2 partially resolved, 1 persisting). The 14 without one all persisted. Because a fix claim can itself be a code change, the two measures overlap, and we report them descriptively.

Responses that fell short took four forms (a response can show more than one): \emph{partial coverage}, fixing some flagged paths and leaving others, as in Case~1; \emph{defective protection}, a guard that cannot run, such as a sanitizer in Case~2 that calls a library the page never loads; a change that \emph{alters what the scanner sees} rather than the condition, such as Autofix edits to a sanitizer mock in a test file of \texttt{tomacheese/tomacheese.com\#833}; and a described change \emph{absent from the merged code}, as in \texttt{billlzzz10/notion-mcp-server\#35}, where a later agent commit reverted the applied suggestion. These forms describe the 3 claimed fixes that were not fully resolved (2 partially resolved, 1 persisting). The other 14 persisting concerns drew no fix claim. Among the 34 fixes for inapplicable warnings, 13 show one, most often a scanner-directed edit (6).

\begin{figure*}[!t]
  \centering
  \includegraphics[width=\textwidth]{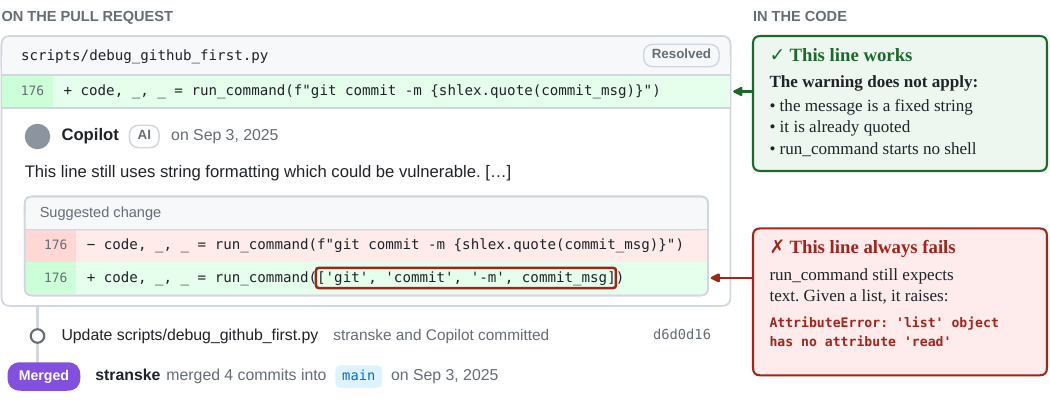}
  \caption{One case followed through the code
  (\texttt{stranske/Portable-Alpha-Extension-Model\#575}). Left: the review
  thread, redrawn in GitHub's layout; the record shows an applied suggestion,
  a resolved thread, and a merge. Right: our reading of the code. The warning
  did not apply to the reviewed line, and the suggested line passes a list to
  a helper that expects a string, so the script can no longer commit its
  changes. The comment and code are verbatim, with indentation removed;
  [\ldots] marks a cut.}
  \label{fig:breaking}
\end{figure*}

\paragraph{Fixing what was not broken.} A fix for a warning that does not apply is not always harmless. In 5 concerns on 3 PRs, the change made in answer to an inapplicable warning broke the code it touched. In Case~2 (3 concerns), applied Codacy suggestions make a development script (2 concerns) and a navigation guard (1) reference functions and a variable that do not exist, so both throw. In \texttt{stranske/Portable-Alpha-Extension-Model\#575}, an applied Copilot suggestion passes a list where a string is expected, so the script's commit step always fails; we reproduced this locally (Figure~\ref{fig:breaking}). In a third PR, an applied scanner suggestion turned a correct HTML-escaping helper into one that returns its input unescaped, creating the kind of flaw the warning had wrongly alleged. Changes made under plausible warnings broke code in 2 further concerns. In Case~1, one concern, three edits that cleared Checkov findings each leave the application unable to run, by our reading of the code (Figure~\ref{fig:cases}). In Case~2, the merged sanitizer calls DOMPurify, which is never loaded, so every page that uses it throws; the warning it was meant to address persists. We reproduced one of these breakages by running the code. The other six are inferred from reading it. In none of these 7 concerns (5 inapplicable, 2 plausible, on 4 PRs) does the thread notice the breakage.

\medskip\noindent
\colorbox{gray!15}{\parbox{\dimexpr\linewidth-2\fboxsep\relax}{%
\textbf{RQ2:} 17 of 32 plausible concerns were incomplete at merge, including every one left without a claim; 5 fixes for inapplicable warnings appear to have broken the code they touched (1 reproduced).%
}}

\subsection{RQ3: What evidence was retrievable?}
\label{sec:rq3}

\noindent\emph{What revision-specific evidence and links were publicly retrievable for assessing each recorded closure?}

\medskip\noindent
We had to read the changed code ourselves to judge whether each concern was resolved. None of the 22 replies claiming a fix cited a test or check on the changed code. For the 33 changes applied without a reply, the only explanation, if any, was a commit message. None cited a test or check. Among the 22 replies that claimed a fix before merge, the merged code supported half in each group: 8 of 16 replies that linked to a commit and 3 of 6 that gave no link. Overall, the merged code supported a repair for 11 of the 22 stated claims and only 4 of the 33 changes applied without a reply. Of those 33 changes, 27 addressed warnings we judged likely inapplicable.

Evidence was \emph{inaccessible}: no alert state was retrievable for any of the 46 scanner-raised concerns, and of those 46, a passing run of the same tool family on the PR after the warning was found for 16, only 8 of them before merge; neither shows that the specific concern was re-evaluated. Where it was retrievable, evidence was sometimes \emph{at odds with} the claim: of the 20 stated claims whose check history we collected, 13 had no security-check result when posted, and 5 of the other 7 were posted while a security check on the PR was failing, and in \texttt{Arcane-Fly/disco\#108} the only CodeQL result bearing on the claim failed 38 seconds after it was made. Except in \texttt{Arcane-Fly/disco\#108}, we did not establish that the failing check tested the flagged condition, so these are claims made alongside a failing check, not claims shown false. These are limits of the public record, not proof that no one tested privately.

Because we collected the record 12 to 18 months after merge, we separate what late collection can explain from what it cannot. It is unlikely to explain the missing references or the claims at odds with a check. A claim's text, its links, and the commits it points to are kept unless their authors delete them, so the absence of any reference to a test or check describes the claims as they were written, not as they decayed. The check runs for the 20 stated claims were retrievable with their timestamps, which is how we can place each claim before, during, or after a failing check. Late collection can explain part of the inaccessible evidence: GitHub expires workflow logs after a configurable retention period, and we could not retrieve alert histories under the access permissions available to us. We also captured no check data closer to merge. The counts of later passing runs, and the missing alert states, are therefore floors. For anyone auditing a closure later, the claim may still be retrievable when the evidence behind it is not.

\medskip\noindent
\colorbox{gray!15}{\parbox{\dimexpr\linewidth-2\fboxsep\relax}{%
\textbf{RQ3:} None of the 22 stated fix claims pointed to a test or check on the changed code. The merged code supports 11 of them, and 4 of the 33 applied changes.%
}}

\section{Discussion}
\label{sec:discussion}

\paragraph{Main findings.} Most fix claims that the merged code does not support answered warnings that did not apply. Claims on warnings that applied mostly held (15 of 18). What inflated the count of repairs was accepting warnings that did not apply. These drew fixes at a similar rate to warnings that did apply (34 of 57 against 18 of 32), and some of those fixes broke working code. Push-back was rare, but where it occurred the code supported it. All 7 reasoned rejections were borne out, so participants could judge a warning correctly when they engaged with it, but they seldom did. Little evidence reached the public record. None of the 22 stated claims cited a test or check, and no alert state was retrievable for any of the 46 scanner-raised concerns. The form of a claim mattered more than its presence: the merged code supports 11 of the 22 stated claims and 4 of the 33 changes applied without a reply, 27 of which answered warnings we judged inapplicable. A later reader who wants to know whether a concern was fixed has to read the code again.

\paragraph{What should count as a repair.} The verification gap depends on which closure signal is counted. We take the 93 security concerns as the baseline, since a request for tests is not a security repair. A merge counts all 93. A fix claim counts 55 (22 stated, 33 applied), of which the merged code supports 15 (11 stated, 4 applied). The other 40 answer warnings that did not apply (34) or could not be assessed (3), or were not fully resolved (3). A resolved thread counts 24. Of the 93, only the 69 raised in inline review threads can be resolved, and the merged code supports 3 of the 24. Repair and handling are different quantities, and we report both. Of the 93, the merged code supports a repair for 15; 38 were correctly handled once a reasoned rejection and an inapplicable warning left alone count as correct, and 22 once inapplicable warnings left unchanged without a recorded judgment are excluded. We report each of these beside its parts and give no single accuracy figure for a closure signal. Answering a warning that does not apply and leaving a repair incomplete have different causes and remedies, and one number would merge them; the same holds for the two forms of claim, where the merged code supports 11 of 22 stated claims against 4 of 33 applied changes.

\paragraph{Using the protocol.} Table~\ref{tab:protocol} turns our coding into four questions that anyone scoring a security repair can ask. We ask them in order. Applicability is judged first, at the reviewed revision and before any reply is read, so that a confident reply cannot influence the verdict. Only a warning that applies has a repair to assess. The second question then asks what condition remains on every flagged path in the merged code, not whether the flagged line changed. The third asks what supports that verdict, and the fourth whether a reader without our access could check it. Each question needs only public artifacts: the warning, the code at two revisions, and the thread. A benchmark can apply the protocol to its own tasks, and a maintainer can apply it to a single PR. We keep the questions separate because they fail separately. A warning can be wrong while its fix is harmless, or right while its fix is incomplete, and a single pass rate would hide which happened. This gives three rules for maintainers, benchmarks, and agent evaluations: satisfying an inapplicable warning is not a repair, a change is not a resolution, and a passing tool run is not an assessment of the code.

\begin{table}[!ht]
  \caption{Four questions for scoring a security concern, and what each
  showed in our data. Answering one does not settle the others.}
  \label{tab:protocol}
  \centering
  \small
  \renewcommand{\arraystretch}{1.15}
  \begin{tabularx}{\columnwidth}{@{}>{\raggedright\arraybackslash}p{1.7cm} >{\raggedright\arraybackslash}X >{\raggedright\arraybackslash}p{2.3cm}@{}}
    \toprule
    Question & Evidence it needs & What we found \\
    \midrule
    Does the warning apply? & The reviewed revision and what supports or defeats the warning & 57 of 93 did not apply \\
    What remains at merge? & The condition on every flagged path in the merged code & 17 of 32 plausible concerns incomplete \\
    What supports that? & Code reasoning, a targeted test, or a relevant tool result on that revision & 116 verdicts by reading, 4 by running code; no claim cited a test \\
    Can another reader check it? & Links from the concern to the revision, the rationale, and any test & No alert state for any of 46 scanner concerns \\
    \bottomrule
  \end{tabularx}
\end{table}

\paragraph{Both sides of the exchange.} Trust calibration usually asks whether a developer should rely on an agent's output. In our data, the more common failure was in the other direction: warnings that did not apply were acted on as if they did. These fixes did not come mainly from accounts with an agent signature. User accounts made 26 of the 34 fixes for inapplicable warnings, most by applying a tool's suggestion, and coding agents made 8 (Table~\ref{tab:whofixed}). Coding agents also made 5 of the 7 rejections. A user account may still be driven by an agent, so this shows where the platform recorded the fix, not who decided it. An applied change closes a concern in the record just as a stated claim does, so an evaluation should score both. In our sample, no kind of participant, whether scanner, AI reviewer, agent, or user account, was reliable enough that its word could stand in for reading the code.

\paragraph{Implications.} A bot that answers a review comment, whether a coding agent or a review tool, should report a finding as \emph{Fixed} only when it can link to a reproducible check specific to that finding that fails on the flagged revision and passes on the proposed one. The review thread should keep the check, both commit identifiers, and both results. Without that evidence, the bot should report \emph{Fix unverified}. If an existing guard already blocks the reported behavior, it should record \emph{Inapplicable} and cite the guard. The before-and-after requirement matters most, because a check that passes on the proposed revision may also have passed before the edit, for example when a guard already handled the case. This is the situation behind the claimed fixes on 34 of the 57 likely inapplicable warnings. Maintainers can ask for this evidence before they merge, and platforms could link each finding to the revision that closed it and keep alert states readable after merge. Agent evaluations should score applicability, repair, closure evidence, and preservation of working behavior separately, and give credit for justified rejections.

\paragraph{Future work.}
We plan to automate the four-question protocol using
before-and-after checks to assess repairs and detect
regressions at scale. We will also examine whether each
PR resolves the security issue it originally set out
to fix. Capturing scanner alerts at merge and following
unresolved concerns across subsequent commits would
help establish their longer-term consequences. We also
plan to test whether requiring evidence of a repair or
a reference to an existing guard reduces unnecessary
changes in response to inapplicable warnings.
\section{Limitations}
\label{sec:limitations}

\paragraph{Sample size.} Requiring a security fix, a reachable repository, review by another account, and a concern raised before merge takes 2{,}830{,}284 agent-authored PRs down to 74, and each concern took a close reading of the warning, the code at two revisions, and the thread. Several findings rest on small groups: 32 plausible concerns, 7 reasoned rejections, and 7 breaking fixes. We report counts with intervals computed over PRs, and the smallest groups show only that rejections can be sound and that fixes for non-problems can break code, not how often either happens across agent-authored PRs. Our main comparison, a fix on 34 of 57 inapplicable warnings against 18 of 32 plausible ones, has wide intervals, and we claim only that the rates are similar, not that they are equal.

\paragraph{Concern extraction.} Two coders labelled concerns extracted with language-model assistance. We randomly sampled 30 of the 156 merged PRs with no extracted concern and, again with model assistance, re-read every review, inline comment, and conversation comment from other accounts. We found no missed security concerns. One comment requested a CVE citation, which our codebook classifies as a verification request. With 0 misses in 30 PRs, the 95\% upper confidence bound on the share of these 156 PRs containing a missed concern was below 12\%.

\paragraph{What labels mean.} Our labels assess warning applicability and resolution. Exploitability and overall security remain unverified. Fix claims nearly always accompanied edits, so we cannot separate their effects. The seven breaking fixes we observed are a lower bound, because we did not systematically check all 120 concerns for breakage. Only one of them was reproduced by running the code. Our \emph{correctly handled} count inherits these limits and adds one of its own: it credits an inapplicable warning left unchanged as correctly handled on outcome alone, although the record shows no judgment behind it, which is why we also report the stricter count of 22.

\paragraph{What the record shows.} Local tests and off-platform discussions may leave no
public trace, and checks retrieved 12--18 months after
merge provide only a lower bound. Of 2{,}119 security-fix
PRs, 783 were unreachable, introducing potential selection
bias. Our sample required an agent signature, outside
review, and a merge. Excluding 35 unmerged PRs may
undercount rejections. Account identity alone cannot
establish authorship. Without human-authored PRs for
comparison, we cannot determine whether the verification
gap differs by authorship. Our verdicts cover only
concerns raised during review, leaving each PR's
original security fix unassessed.

\paragraph{Who labelled.} Both coders are authors trained on the same codebook, so high agreement shows that the rules can be applied consistently, not that they are the right rules; an outside coder might draw the boundary cases differently. The codebook itself was shaped partly by language-model labelling rounds. Agreement on outcome among concerns both coders judged plausible rests on only 29 concerns.

\section{Conclusion}

A security warning on an agent-authored pull request
raises two distinct questions: whether the warning
applies and whether the merged code resolves it.
Across 93 security concerns, we identified 55 fix
claims, of which the merged code supported 15 repairs.
Of the remaining 40 claims, 34 concerned warnings
we judged likely inapplicable. When a plausible
warning drew a fix claim, the merged code fully
resolved it in 15 of 18 cases. These findings highlight the importance of assessing
warning applicability before crediting a security
repair. They also show why justified rejections
deserve recognition when evaluating how review
concerns are handled. Our four-question protocol
and concern-level dataset provide a basis for
evaluating security review outcomes across coding
agents, review tools, and software development
workflows.

\section*{Ethics Statement}

We used only public GitHub data and ran every test offline on local checkouts. We release salted hashes of account identifiers, report accounts only by kind (scanner, AI review tool, coding agent, user account), and make no claim about the conduct or competence of any individual.

\paragraph{What we name and withhold.}
To support verification, we identify PRs except where
a plausible concern remained unresolved at merge or
a change introduced a new flaw. We pseudonymize the
14 affected repositories, referring to the two discussed
in detail as Case~1 and Case~2. For both cases, we
describe only the original warning, the public diff,
and our assessment of the merged code. We neither
attempted exploitation nor probed running deployments,
and we omit exploit details. Pseudonymization cannot
prevent a determined reader from matching details to
public PRs. The public artifact uses the same pseudonyms,
and we share the original identifiers with researchers
on request.

\paragraph{Maintainer notice.} We notified the maintainers of all 14 repositories that carry either a plausible concern not fully resolved at merge (13 repositories, 17 concerns) or a flaw introduced by a change we studied (1 repository). Where a repository offered the platform's private advisory channel, the notice named the PR and the concern and gave the affected code paths and our reasoning. Otherwise we opened an issue that asked only for a private contact, or gave the minimal description that the repository's security policy asks for, and we send the details once a maintainer replies. We offered to withhold any detail and to delay release of the affected records, and we will honor any such request. We sent the notices on 4 December 2026, 6 through the private advisory channel and 8 as public issues. By 10 December 2026, 3 maintainers had replied. One maintainer acknowledged our private advisory within
24 hours and opened a dedicated issue to address all three
reported concerns. Two maintainers who received a contact request enabled private vulnerability reporting, and we sent each of them the full notice through that channel on 10 December 2026. No maintainer has asked us to withhold a detail or to delay the release. We are still waiting for replies from the other maintainers.

\paragraph{Artifact availability.}
The replication package will be available at
\url{https://github.com/Niruthiha/fixcheck}.
It includes the concern-level judgments, supporting
evidence, codebook, and replication scripts. We pseudonymize
account identifiers using salted hashes and withhold
identifying details for repositories with unresolved
concerns or newly introduced flaws. 
\clearpage
\bibliography{references}
\end{document}